\pdfoutput=1
\expandafter\def\csname ver@epstopdf-base.sty\endcsname{2020/01/24}
\documentclass[ba]{imsart}\usepackage[]{graphicx}\usepackage[]{xcolor}
\makeatletter
\def\maxwidth{ %
  \ifdim\Gin@nat@width>\linewidth
    \linewidth
  \else
    \Gin@nat@width
  \fi
}
\makeatother

\definecolor{fgcolor}{rgb}{0.345, 0.345, 0.345}

\usepackage{framed}
\makeatletter
 {\par\unskip\endMakeFramed%
 \at@end@of@kframe}
\makeatother

\definecolor{shadecolor}{rgb}{.97, .97, .97}
\definecolor{messagecolor}{rgb}{0, 0, 0}
\definecolor{warningcolor}{rgb}{1, 0, 1}
\definecolor{errorcolor}{rgb}{1, 0, 0}
\newenvironment{knitrout}{}{} 

\usepackage{alltt}
\RequirePackage{amsthm,amsmath,amsfonts,amssymb}
\RequirePackage[authoryear]{natbib}
\RequirePackage[colorlinks,citecolor=blue,urlcolor=blue]{hyperref}
\RequirePackage{graphicx,booktabs,xcolor}

\pubyear{2026}
\volume{TBA}
\issue{TBA}
\firstpage{1}
\lastpage{2}

\startlocaldefs
\newcommand{\E}{\mathbb{E}}
\newcommand{\Prob}{\mathbb{P}}
\newcommand{\KL}{\mathbb{KL}}
\newcommand{\Var}{\mathrm{Var}}
\newcommand{\IM}{\textsf{IM}}
\newcommand{\IMCV}{\textsf{IMCV}}
\newcommand{\g}{\boldsymbol{\gamma}}
\newcommand{\rhoj}[1][\g]{\rho_{j}(#1)}
\endlocaldefs

\IfFileExists{upquote.sty}{\usepackage{upquote}}{}
\begin{document}

\begin{frontmatter}
\title{Contributed Discussion of ``Variance Reduction for Independent Metropolis''}
\runtitle{Contributed Discussion}

\begin{aug}
\author[A]{\fnms{Merlise A.}~\snm{Clyde}\ead[label=e1]{clyde@duke.edu}}
\address[A]{Department of Statistical Science,
Duke University\printead[presep={,\ }]{e1}}
\runauthor{M. A. Clyde}
\end{aug}
\end{frontmatter}

IMCV promises substantial variance reduction when  $q$ is close to $\pi$ and $\E_q[F]$ is available in closed form. Model spaces $\{0,1\}^p$ in Bayesian variable selection are a natural test of both, with posterior $\pi(\g)$  and adaptive proposals $q(\g)$ that factor as a product 
\begin{equation}
  \label{eq:prop-bin}
  q(\g) = \prod_{j=1}^p q_j(\gamma_j\mid\g_{<j}) =
  \prod_{j=1}^p \rhoj^{\gamma_j}\,\{1-\rhoj\}^{1-\gamma_j},
  \quad
  \rhoj \equiv \Prob_q(\gamma_j = 1\mid\g_{<j})
\end{equation}
of conditional Bernoulli distributions, where $\g_{<j} = \gamma_1, \ldots, \gamma_{j-1}$. Family (\ref{eq:prop-bin}) includes the product of independent Bernoulli distributions where $\rhoj$ does not depend on $\g_{<j}$ and is set to estimates of the posterior inclusion probabilities (PIPs) \citep{grif:latu:stee:2021}.   \citet{scha:chop:2013}  estimate $\rhoj$ via sparse logistic regression from current samples incorporating linear terms for $\g_{<j}$; we extend this to allow for pairwise products of these indicators. Following \citet{qaqi:2003},  $\rhoj$  may be linear in $\g_{<j}$, with coefficients  from a (penalized) least-squares fit.  For all methods,  $\rhoj$ is restricted to $[\delta, 1-\delta]$, so that $q > 0$ on every model and the weights $\pi(\g)/q(\g)$ are bounded (A3).  While samples from $q$ are inexpensive, $\E_q[F]$ is rarely tractable once $q$ has dependence.

We focus on estimation of PIPs, $F(\g) = \gamma_j$, using the  \texttt{UScrime} data
($p = 15$) with the Jeffreys--Zellner--Siow prior on regression parameters and a
Beta-Binomial(1,1) prior on model size. We enumerate
all $2^{15}$ models to obtain $\pi$ and fit each family to $\pi$ by
$\pi$-weighted (penalized) maximum likelihood, minimizing $\KL(\pi\,\|\,q)$ (least squares for the linear family), not the $\KL(q\,\|\,\pi)$ of the authors' adaptation scheme, giving the \emph{oracle} $q_*$ of 
the family, for which $\E_{q_*}$ is computed exactly. Table~\ref{tab:limit} 
gives the acceptance rate, both $\KL$ divergences and the potential
variance reduction factor over the 15 PIPs, $\mathrm{VRF} = \sum_j \Var(\IM_j)/\sum_j \Var(\IMCV_j)$, largest for the logistic family with pairwise terms. 

When $\E_q[F]$ is not available, the mean of $F$ over $N_q$ i.i.d.\ draws from $q$
may be used in its place. This adds about $\Var_q(F)/N_q$ to the variance of IMCV
with $n$ draws. If $q$ is close to $\pi$, $\Var_q(F)$ is close to the asymptotic
variance of IM, so the VRF is capped near $N_q/n$ whatever the family: 
2.1 for the logistic family with pairwise terms at $N_q = 2n$, against 41.5 with $\E_q$ exact. Averaging $\rhoj$ instead of $\gamma_j$ (Rao--Blackwellization) replaces $\Var_q(\gamma_j)$ by the smaller $\Var_q\{\rhoj\}$ and recovers much of the gain (Table~\ref{tab:limit}); for the linear family, $\E_q[\gamma_j]$ is exact unless $\rhoj$ is truncated.

\begin{table}[h]\centering\small
\caption{\texttt{UScrime}, oracle $q_*$: VRF, the ratio of the summed variances of the 15 PIPs (medians, ten replicates of 100 chains of $n = 2^{14}$), with $\E_q$ exact or from $N_q = 2^{15}$ draws.}\label{tab:limit}
 \begin{tabular}{@{}lrrrrr@{}}\toprule
& & \multicolumn{2}{c}{KL} & \multicolumn{2}{c}{VRF}\\\cmidrule(lr){3-4}\cmidrule(l){5-6}
family & acceptance & $(q_*\,\|\,\pi)$ & $(\pi\,\|\,q_*)$ & $\E_q$ exact & $\hat\E_q = $ mean $\rhoj$\\\midrule
 product Bernoulli & 0.37 & 1.627 & 0.930 & 1.0 & 1.0\\
linear (Qaqish) & 0.82 & 0.223 & 0.078 & 3.5 & 3.5\\
logistic (S\&C) & 0.80 & 0.082 & 0.074 & 4.0 & 3.5\\
logistic + pairwise & 0.95 & 0.010 & 0.006 & 41.5 & 10.9\\ 
\bottomrule\end{tabular}\end{table}

Outside the ideal setting above, $q$ must be learned from $T$ training draws. 
We compare $\hat q_{\textrm{iid}}$, fit to $T$ i.i.d.\ draws from $\pi$
(isolating the error from a finite training
sample), with $\hat q_{\textrm{MC}}$, fit to $T$ draws of an
add--delete--swap Metropolis--Hastings algorithm; both tend to
the oracle $q_*$ as $T \to \infty$.  Figure~\ref{fig:lc} shows the VRF for $n = 2^{14}$ samples from $\hat{q}$ as $T$
and $N_q = \max(n, T/2)$ grow. The
product, linear and logistic families level off at their oracle values by $T \approx 2^{16}$ for $\hat q_{\textrm{iid}}$ and $2^{18}$ for $\hat q_{\textrm{MC}}$.  With pairwise terms the VRF passes 10 at $T = 2^{14}$ for $\hat q_{\textrm{iid}}$, but only at
$T = 2^{18}$ for $\hat q_{\textrm{MC}}$, eight
times the size of the model space, reflecting the cost of training $q$ on a correlated chain.

\begin{knitrout}
\definecolor{shadecolor}{rgb}{0.969, 0.969, 0.969}\color{fgcolor}\begin{figure}[!t]

{\centering \includegraphics[width=0.85\textwidth]{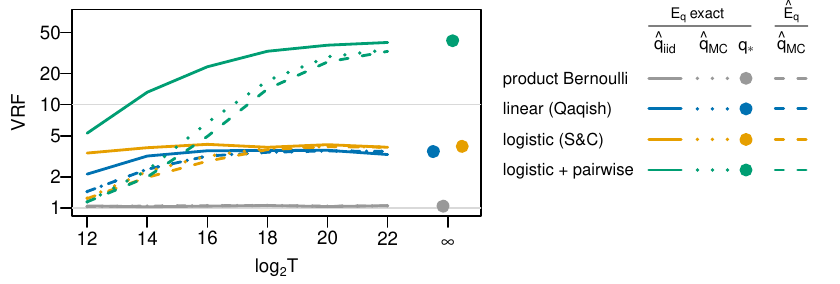} 

}

\caption{\texttt{UScrime}: VRF against the number $T$ of training draws, with $\E_q$ exact or estimated by the mean of $\rhoj$ over $N_q = \max(n, T/2)$ draws from $q$; medians over ten training runs of 100 chains of $n = 2^{14}$ steps.  Points represent the oracle $q_*$ as $T \to \infty$.}\label{fig:lc}
\end{figure}

\end{knitrout}

The example illustrates that IMCV can reduce the variance of IM substantially for binary spaces, once $q$ captures the dependence among the $\gamma_j$. Improved methods for learning $q$ through continued adaptation are promising; however, as the computational cost  grows with $p$, it remains to be seen whether IMCV is competitive with other MCMC methods in higher-dimensional settings. With estimates of $\E_q[F]$, our
estimator lies between the authors' (12) and (13): does their theory extend to an $\E_q$ estimated from draws from $q$ that include the chain's own proposals?

\bibliographystyle{ba2}
\bibliography{discussion}
\end{document}